\documentclass[conference]{IEEEtran}
\IEEEoverridecommandlockouts
\usepackage{cite}
\usepackage{graphicx}
\usepackage{xurl}
\usepackage{amsmath,amssymb,amsfonts}
\usepackage{textcomp}
\usepackage{booktabs,tabularx}
\usepackage{xcolor}
\usepackage[colorlinks,urlcolor=blue,linkcolor=blue,citecolor=blue]{hyperref}
\newcolumntype{Y}{>{\raggedright\arraybackslash}X}
\begin{document}

\title{NL2QConfig: Translating Non-Functional Requirements into Quantum Settings}

\author{\IEEEauthorblockN{Joseph Bronyah}
\IEEEauthorblockA{\textit{University of Tennessee}\\
Knoxville, TN, USA \\
jbronyah@vols.utk.edu}
\and
\IEEEauthorblockN{Nasir U. Eisty}
\IEEEauthorblockA{\textit{University of Tennessee}\\
Knoxville, TN, USA \\
neisty@utk.edu}
}

\maketitle

\begin{abstract}
Quantum programs can execute successfully yet consume unnecessary 
resources or deliver insufficient sampling precision. As large 
language models (LLMs) increasingly assist quantum software 
development, can they translate human priorities into appropriate 
execution settings? We introduce NL2QConfig, a framework connecting 
natural-language non-functional requirements to measurement shots 
and transpiler optimization levels through semantic scoring and 
paired circuit evaluation. We evaluate seven LLMs and a keyword 
heuristic across 540 synthetic and 18 repository-grounded 
reconstructed stories. Although LLMs achieve semantic pass rates 
of 58.9\%--69.8\% on synthetic stories, compared with 40.0\% for 
the heuristic, a configuration that ignores requirements achieves 
70.0\% under the primary rubric, exposing the limitations of 
semantic scoring. Execution-grounded evaluation reveals consequences 
hidden by these scores: failed speed/cost translations consume a 
median of 77.4 times the reference modeled QPU time, while failed 
accuracy-focused translations appear cheaper at the expense of 
sampling precision. Counterfactual analysis further disentangles 
the contributions of shot budgets and compiler optimization. 
Although bounded by curated references and small proxy circuits, 
our findings demonstrate why trustworthy AI-assisted quantum 
configuration requires evaluating operational consequences rather 
than relying on semantic agreement alone.
\end{abstract}

\begin{IEEEkeywords}
quantum software engineering, large language models, non-functional requirements, quantum configuration, transpiler optimization
\end{IEEEkeywords}

\section{Introduction}\label{sec:introduction}

Quantum programs that execute successfully do not 
necessarily satisfy their intended requirements. Consider two 
scientists using the same quantum algorithm: one seeks rapid 
exploratory results, while the other requires precise estimates 
to support a scientific conclusion. Although their circuits may 
be identical, their execution settings should reflect different 
priorities. Translating these priorities into appropriate execution 
choices is a fundamental challenge in quantum software engineering 
(QSE)~\cite{piattini2020talavera,sepulveda2024requirements}.

Increasing the measurement budget from tens to thousands of shots 
may improve sampling precision but undermine a requirement for 
rapid, low-cost exploration. Conversely, an accuracy-focused 
workload may appear computationally efficient simply because its 
sampling budget is inadequate. Compiler optimization introduces 
another trade-off by potentially reducing gate counts and execution 
time at the expense of additional compilation effort. Such 
configuration decisions can be syntactically valid and semantically 
plausible yet operationally unsuitable.

As large language models (LLMs) increasingly assist software 
development, they offer an opportunity to bridge the gap between 
human intent and quantum execution. However, how can developers 
determine whether an AI-generated configuration preserves the 
intended resource and quality trade-offs? Answering this question 
requires looking beyond agreement with expected settings to examine 
their execution consequences.

We introduce NL2QConfig, a framework that translates natural-language 
user stories into two Qiskit parameters: \texttt{shots} and 
\texttt{optimization\_level}. These parameters provide complementary 
control over repeated sampling and compiler 
transformations~\cite{qiskitoptimization}. More shots reduce sampling 
uncertainty but do not eliminate systematic noise, while higher 
optimization levels do not guarantee better application accuracy 
or enable error mitigation. Together, they provide a focused proof 
of concept for connecting requirements to execution behavior. 
NL2QConfig supports inspectable configuration decisions, particularly 
when requirements originate from non-specialists or when similar 
decisions must be made repeatedly.

Our evaluation connects two complementary perspectives. First, 
deterministic semantic scoring measures agreement with curated 
requirement categories and reference optimization levels. Second, 
paired evaluation of predicted and reference configurations on 
identical proxy circuits examines modeled QPU time, illustrative 
cost, sampling-distribution error, and circuit structure. This 
distinction is essential: semantic agreement does not guarantee 
operational suitability, just as lower resource consumption does 
not guarantee requirement satisfaction.

This article makes three contributions: (1) a framework 
connecting natural-language non-functional requirements (NFRs) to 
quantum execution consequences; (2) an evaluation of seven LLMs 
and a keyword heuristic across 540 synthetic and 18 repository-grounded 
reconstructed stories; and (3) a counterfactual analysis separating 
shot-budget and compiler-optimization effects, complemented by 
provenance and rubric-sensitivity checks. Our findings expose the 
limitations of semantic scoring and demonstrate the importance of 
execution-grounded evaluation for trustworthy AI-assisted quantum 
configuration, subject to the constraints of curated references 
and proxy circuits.

\section{Background}\label{sec:background}

\subsection{Quantum Requirements and Software Quality}

The Talavera Manifesto calls for disciplined engineering practices 
in quantum software development~\cite{piattini2020talavera}. While 
quantum software engineering research has largely emphasized 
testing~\cite{destefano2023quantumfrontier}, translating requirements 
into quantum-specific engineering decisions remains an important 
challenge~\cite{sepulveda2024requirements}. Sodhi and Kapur further 
highlight how quantum-platform characteristics influence software 
quality attributes and lifecycle activities~\cite{sodhi2021quantum}. 
Together, these studies motivate treating execution settings as 
engineering decisions that connect stakeholder priorities to 
computational behavior.

Two fundamental settings illustrate this connection. A shot is a 
repeated circuit execution yielding a sample from a measurement 
distribution. For a fixed outcome probability $p$, the empirical 
frequency has variance $p(1-p)/s$ under independent sampling with 
$s$ shots. Increasing shots improves sampling precision without 
necessarily improving underlying hardware behavior. The transpiler 
optimization level, ranging from 0 to 3, controls compilation 
effort and transformations~\cite{qiskitoptimization}. Its effects 
depend on circuit structure and the target backend. Neither 
parameter has a universally preferable value; their suitability 
depends on the scientific objective and resource constraints.

\subsection{Quantum Testing and LLM-Assisted Programming}

Quantum software analysis addresses correctness challenges that 
conventional techniques may overlook. LintQ, for example, introduces 
quantum-specific abstractions and static analyses to identify 
potential defects in Qiskit programs~\cite{lintq2024}. However, 
a program without detectable defects may still execute with 
settings that undermine its intended requirements. Configuration 
quality therefore complements program correctness.

LLMs have emerged as promising tools across software engineering 
tasks, with their effectiveness closely tied to benchmark and 
evaluation design~\cite{hou2024llmse}. In quantum computing, 
Henderson et al. investigate GPT-4-based circuit generation for 
IBM and Xanadu platforms~\cite{henderson2025programming}. QuanBench 
evaluates 44 code-generation tasks through functional correctness 
and quantum semantic equivalence~\cite{guo2025quanbench}. PennyLang 
supports retrieval-augmented PennyLane code 
generation~\cite{pennylang2026}, while Siavash and Moin explore 
LLM-assisted Qiskit code generation from UML 
models~\cite{siavash2025llmqcode}.

These efforts primarily address how quantum programs are 
constructed or transformed. NL2QConfig addresses a complementary 
question: how should an existing quantum program be configured 
to reflect stakeholder priorities? Rather than evaluating code 
correctness or quantum semantic equivalence, we examine whether 
AI-generated execution settings preserve intended resource and 
sampling trade-offs.

\subsection{Natural Language to Executable Configuration}

The gap between plausible configurations and operational behavior 
extends beyond quantum computing. Zhang et al. evaluate the 
deployability of LLM-generated infrastructure-as-code and use 
execution feedback for refinement~\cite{zhang2026deployability}. 
Yang et al. investigate interactive clarification of ambiguous 
infrastructure requirements before configuration 
generation~\cite{yang2026ambigiac}. These studies highlight the 
importance of evaluating generated configurations beyond syntax 
and reference agreement.

Quantum configuration introduces a distinctive challenge: 
inappropriate settings can alter resource consumption and sampling 
precision without causing execution failures. NL2QConfig therefore 
combines semantic scoring with execution-grounded evaluation. 
Input-independent configurations serve as diagnostic controls, 
revealing how much semantic agreement is achievable without 
interpreting requirements. Evaluating their operational consequences 
then distinguishes scoring permissiveness from configuration 
suitability. This distinction is central to assessing trustworthy 
AI-assisted quantum configuration.

\section{Study Design}\label{sec:studydesign}
\subsection{Research Questions}

To understand whether AI-generated quantum configurations reflect 
stakeholder priorities and preserve intended computational trade-offs, 
we investigate three questions:

\begin{itemize}
\item \textbf{RQ1:} How effectively do LLMs 
translate natural-language NFRs into quantum configurations compared 
with a keyword heuristic?
\item \textbf{RQ2:} How does translation 
performance vary between synthetic and repository-grounded 
reconstructed stories?
\item \textbf{RQ3:} What resource and sampling 
consequences accompany failed translations, and how do shots and 
compiler optimization contribute?
\end{itemize}

Our exploratory study uses identical predictions for semantic and 
operational evaluation, ensuring that differences arise from the 
evaluation criteria rather than new model responses. Sensitivity 
analyses are diagnostic rather than confirmatory.

\subsection{Datasets and Reference Configurations}

\begin{table}[t]
\caption{Datasets and reference categories. Counts represent 
speed/balanced/accuracy requirements. Reconstructed stories are 
derived from repositories rather than naturally occurring 
stakeholder requirements.}
\label{tab:data}
\centering\footnotesize
\setlength{\tabcolsep}{3pt}
\begin{tabularx}{\columnwidth}{@{}l r l Y@{}}
\toprule
Tier & $N$ & Counts & Construction\\
\midrule
Synthetic & 540 & 216/162/162 & 54 domain--algorithm prompts 
crossed with 10 NFR profiles\\
Reconstructed & 18 & 2/1/15 & Project repositories and 
challenge statements\\
\bottomrule
\end{tabularx}
\end{table}

We construct two complementary datasets representing controlled 
requirement variations and repository-grounded scenarios 
(Table~\ref{tab:data}).

The synthetic dataset crosses 54 domain--algorithm prompts with 
ten constraint profiles: four emphasizing speed/cost, three 
balanced/scaling needs, and three accuracy/noise concerns. 
Application domains include logistics, chemistry, finance, 
cybersecurity, materials, energy, climate, drug discovery, 
aerospace, and traffic. Stories are generated using 
\texttt{google/gemma-3-12b-it} with temperature 0.7 and a 
512-token limit, yielding 540 records.

Each profile defines a reference configuration independently of 
model predictions. Speed profiles use 10, 100, or 256 shots 
with optimization level 0 or 1; balanced profiles use 1024 or 
2048 shots with level 1 or 2; accuracy profiles use 8192 or 
10000 shots with level 3. These settings operationalize experimental 
priorities rather than prescribe universally optimal configurations. 
The ten stories sharing a domain prompt form a block for 
statistical comparisons.

The reconstructed dataset draws on ten individual project/challenge 
sources and eight challenges from an additional repository. One 
author extracted the stakeholder, objective, algorithm, constraints, 
story, and reference settings, while the second reviewed the 
annotations. Following adjudication of six disputed records, 
agreement reached 100\% across all 18 records 
($\kappa=1.0$)~\cite{cohen1960}. This reflects post-adjudication 
consensus rather than independent annotation reliability. Because 
the sources do not contain naturally occurring user stories for 
this task, we describe them as \emph{repository-grounded 
reconstructed stories} with \emph{curated reference configurations}.

For each record, we documented source URLs, verified commits, 
file and notebook-cell locations, supporting quotations, checksums, 
and annotation rationales. These records distinguish documented facts from 
inferred stakeholder priorities and numerical settings.

Importantly, repository evidence does not always determine a 
unique configuration. The stellar-classification project motivates 
GPU acceleration without specifying QPU shots~\cite{stellarartifact}. 
A QDC market-split notebook uses a 10000-shot default compared 
with our curated reference of 15000, while the implicit-solvent 
challenge leaves shot selection open~\cite{qdcartifact}. We retain 
the curated references for consistent comparison and examine 
category uncertainty separately. Operational deviations therefore 
represent differences from study references, not independently 
established optima.

\subsection{Translation Agents and Keyword Baseline}

We evaluate seven LLMs: Qwen 80B, Qwen 235B, GPT OSS 120B, 
DeepSeek v4Pro, Gemma 4 31B, GPT 5.4, and Claude Sonnet 4.6. 
Each receives only the user-story text and returns a JSON 
configuration containing predicted shots and optimization level. 
The prompt provides two examples: urgent dispatch maps to 
$(100,0)$ and overnight high-precision chemistry to $(8192,3)$. 
Reference configurations and separate NFR annotations remain 
unavailable to the models.

Five open models are accessed through Hugging Face and the 
remaining two through OpenAI and Anthropic. One prediction per 
model and story is stored and used for all analyses.

For comparison, an author-defined keyword heuristic maps 
\texttt{speed}, \texttt{fast}, \texttt{immediate}, 
\texttt{latency}, \texttt{real-time}, or \texttt{prototype} 
to $(100,0)$. Matches to \texttt{accuracy}, \texttt{precision}, 
\texttt{exact}, \texttt{fidelity}, or \texttt{error mitigation} 
map to $(8192,3)$, with $(1024,1)$ as the fallback. Speed 
terms take precedence when both categories match. This heuristic 
provides a task-specific lexical baseline rather than an expert 
or literature-validated comparator.

\subsection{Deterministic Semantic Scoring}

We first assess whether predicted configurations agree with 
curated requirement categories. Reference categories are fixed 
before scoring: speed/cost for $s^*\leq1000$, balanced for 
$1000<s^*\leq2048$, and accuracy for $s^*>2048$, where $s^*$ 
denotes reference shots. Table~\ref{tab:rubric} defines the 
corresponding prediction bands.

\begin{table}[t]
\caption{Shot criteria for primary semantic scoring and a 
non-overlapping sensitivity variant. Reference categories and 
optimization tolerance remain unchanged.}
\label{tab:rubric}
\centering\footnotesize
\begin{tabular}{lll}
\toprule
Category & Primary & Non-overlapping\\
\midrule
Speed/cost & $1\leq s\leq1000$ & $1\leq s\leq1000$\\
Balanced & $500\leq s\leq4000$ & $1001\leq s\leq3999$\\
Accuracy & $s\geq2000$ & $s\geq4000$\\
\bottomrule
\end{tabular}
\end{table}

A prediction passes when its shot count is a positive integer 
within the corresponding band and its optimization level is 
an integer in $[0,3]$ differing from the reference by at most 
one. Invalid outputs fail without correction or replacement.

The semantic pass rate (SPR) measures the fraction of all 
predictions satisfying both criteria. It captures configuration 
category agreement rather than textual similarity, hardware 
fidelity, or application success, without relying on an LLM 
judge.

However, overlapping shot bands allow some configurations to 
satisfy multiple requirement categories. To examine this 
permissiveness, we introduce a non-overlapping scoring variant 
and five input-independent controls: $(100,0)$, $(1024,1)$, 
$(8192,3)$, $(500,1)$, and $(2000,2)$. The first represents 
the synthetic-majority baseline and remains fixed across both 
datasets; the last two probe overlapping category boundaries. 
Together, these controls reveal how much semantic agreement 
can be achieved without interpreting stakeholder requirements, 
motivating the execution-grounded evaluation that follows.

\section{Evaluation}\label{sec:evaluation}
A configuration that agrees with a requirement category may still 
produce undesirable computational outcomes. To examine this gap, 
we evaluate predicted and reference configurations under matched 
circuit scenarios, measuring resource consumption, sampling 
precision, and the individual contributions of configuration 
parameters.

\subsection{Matched Circuit Scenarios}

Each story is mapped to an algorithm-family proxy: 
\texttt{QAOAAnsatz} for optimization, \texttt{EfficientSU2} for 
VQE-like tasks, \texttt{ZZFeatureMap} followed by 
\texttt{RealAmplitudes} for QML-like tasks, \texttt{GroverOperator} 
for search, and Pauli evolution as the fallback. Complexity cues 
determine 2, 4, or 8 logical qubits and up to three repetitions 
where supported. These proxies enable controlled comparisons 
rather than reproduce source applications. Unmatched methods, 
such as SQD, may use the fallback without preserving their 
application semantics.

For each valid configuration, predicted and reference settings 
are evaluated on the same circuit across five replicates, using 
a fixed seed base (20271030), stable derived seeds, and identical 
parameter bindings. Circuits are transpiled against the 
\texttt{FakeBrisbane} target with initial layout $[0,\ldots,q-1]$ 
and matched replicate-specific compiler seeds. Bindings and 
compiled circuits are cached by family, width, repetitions, 
optimization level, and replicate, ensuring consistent scenarios 
across methods. Reused scenarios are not independent observations.

Using Qiskit 2.6.1, we evaluate 4464 predictions from seven LLMs 
and the heuristic. Of these, 29 invalid synthetic predictions 
remain semantic failures but are excluded from execution, leaving 
4291 synthetic and 144 reconstructed agent/reference pairs. 
The five constant controls contribute another 2790 pairs, 
yielding 7225 valid pairs and 36125 replicate comparisons. 
Reference shot budgets remain uncapped, including two 
reconstructed settings of 192000 shots.

\subsection{Resource and Cost Consequences}

To quantify how configuration choices affect resource consumption, 
we define an illustrative per-shot execution-time proxy using 
single-qubit gate count $g_1$, two-qubit gate count $g_2$, and 
measurement count $m$:
\begin{equation}
\tau(o)=\left(35g_1(o)+250g_2(o)+5000m(o)\right)10^{-9}.
\end{equation}

Gate counts exclude barriers and delays. Modeled QPU time is 
$T(s,o)=s\tau(o)I$, where $I=50$ for variational-family proxies 
and $I=1$ otherwise. The multiplier represents an assumed 
workload budget rather than optimizer convergence. This additive 
model excludes hardware scheduling, queueing, reset, and 
classical optimization time and therefore estimates resource 
consumption rather than measured hardware latency.

We compare predicted $(s,o)$ and reference $(s^*,o^*)$ 
configurations using the signed time difference 
$\Delta T=T(s,o)-T(s^*,o^*)$, time ratio 
$R_T=T(s,o)/T(s^*,o^*)$, and absolute relative deviation 
$D_T=|\Delta T|/T(s^*,o^*)$. Importantly, $R_T>1$ indicates 
greater modeled resource consumption, whereas $R_T<1$ may 
indicate either resource savings or inadequate sampling.

An illustrative cost model, $C=1.60T$, translates time differences 
into monetary equivalents through $\Delta C=1.60\Delta T$. 
These values represent a transparent scaling of modeled time, 
not provider pricing or an independent outcome. Compilation 
time is measured separately using a monotonic clock and recorded 
in seconds because it depends on machine characteristics and 
system load. Modeled QPU time remains the primary reproducible 
resource metric.

\subsection{Separating Shot and Optimization Effects}

Resource deviations can arise from excessive sampling, compiler 
decisions, or their interaction. To distinguish these contributions, 
we apply an exact, ordered counterfactual decomposition to each 
paired replicate:
\begin{align}
\Delta T_{\mathrm{shots}}&=(s-s^*)\tau(o^*)I,\\
\Delta T_{\mathrm{opt}}&=s[\tau(o)-\tau(o^*)]I,\\
\Delta T&=\Delta T_{\mathrm{shots}}+\Delta T_{\mathrm{opt}}.
\end{align}

The first term isolates changes in shots while preserving the 
reference compilation; the second isolates optimization changes 
at the predicted shot budget. This ordering assigns their 
interaction to optimization. Although the identity holds for 
each replicate, separately aggregated medians need not sum to 
the median total. The decomposition explains parameter 
contributions within the proxy model rather than causal effects 
on stakeholder utility.

We additionally record two-qubit gate differences and hypothetical 
gate-error exposure, $1-(1-0.01)^{g_2}$, assuming independent 
errors with constant probability. This provides a structural 
indicator rather than measured hardware fidelity or a 
comprehensive noise model.

\subsection{Sampling Consequences}

Lower execution cost is not necessarily desirable if it 
compromises sampling precision. We therefore evaluate how 
closely the sampled distribution approximates the exact noiseless 
logical distribution $p$ of the bound circuit. Given an empirical 
distribution $\hat p_s$ obtained through seeded multinomial 
sampling, total variation (TV) error is
\begin{equation}
E_{\mathrm{TV}}(s)=\tfrac12\sum_x|\hat p_s(x)-p(x)|.
\end{equation}

For each paired replicate, we compute 
$\Delta E_{\mathrm{TV}}=E_{\mathrm{TV}}(s)-E_{\mathrm{TV}}(s^*)$. 
Positive values indicate greater sampling-distribution error 
than the reference. Computing the logical distribution before 
hardware compilation isolates finite-shot sampling under the 
assumption of preserved measurement behavior, rather than 
evaluating compiler equivalence or noisy hardware fidelity.

We also record the theoretical standard-error ratio 
$\sqrt{s^*/s}$ for a fixed nondegenerate outcome and the maximum 
observed outcome frequency, $\max_x n_x/s$. We prioritize TV 
error because it captures deviations across the entire 
distribution rather than the concentration of individual 
outcomes. These metrics characterize sampling behavior, not 
application-specific outcomes such as energy-estimation accuracy 
or classifier performance.

\subsection{Aggregation and Statistical Analysis}

Operational metrics are summarized per record using the median 
of five paired replicates. We compare passing and failing 
configurations within each intent category to avoid confounding 
differences across imposed shot bands. Both per-agent and pooled 
summaries are reported, with pooled results interpreted 
descriptively because methods share story templates and cached 
circuit scenarios.

For semantic pass rates, we report exact Clopper--Pearson 
intervals~\cite{clopper1934confidence}, whose binomial interpretation 
assumes independent trials and excludes reference-label uncertainty. 
Synthetic comparisons account for template dependence by 
aggregating paired score differences across 54 ten-story domain 
blocks, using 5000 cluster bootstrap draws and 50000 block sign 
flips with a plus-one correction. We additionally report exact 
paired McNemar tests~\cite{mcnemar1947sampling} for record-level 
comparisons.

Holm correction~\cite{holm1979simple} adjusts the 28 comparisons 
per dataset between seven LLMs and four controls: the keyword 
heuristic, synthetic-majority baseline, and two overlap-boundary 
constants. These procedures address statistical dependence and 
multiple comparisons rather than population representativeness. 
Reconstructed-tier inference remains exploratory given its 
limited size and shared sources.

\section{Results}\label{sec:results}
\subsection{LLMs Improve Translation, but Scores Can Mislead (RQ1)}

\begin{table}[t]
\caption{Semantic agreement on synthetic ($N=540$; percentages) 
and reconstructed ($N=18$; pass counts) stories. P: primary; 
D: disjoint bands. Input-independent controls assess scoring 
sensitivity.}
\label{tab:scores}
\centering\footnotesize
\setlength{\tabcolsep}{4pt}
\begin{tabular}{@{}lrrrr@{}}
\toprule
Method & Syn.-P & Syn.-D & Rec.-P & Rec.-D\\
\midrule
Qwen 80B & 58.9 & 56.9 & 10/18 & 8/18 \\
Qwen 235B & 65.2 & 61.1 & 11/18 & 10/18 \\
GPT OSS 120B & 63.7 & 60.2 & 13/18 & 10/18 \\
DeepSeek v4Pro & 60.6 & 58.0 & 10/18 & 7/18 \\
Gemma 4 31B & 61.5 & 59.6 & 12/18 & 12/18 \\
GPT 5.4 & 69.8 & 62.8 & 15/18 & 12/18 \\
Claude Sonnet 4.6 & 64.8 & 58.5 & 15/18 & 14/18 \\
Heuristic & 40.0 & 40.0 & 2/18 & 2/18 \\
Constant (100,0) & 40.0 & 40.0 & 2/18 & 2/18 \\
Constant (1024,1) & 30.0 & 30.0 & 1/18 & 1/18 \\
Constant (8192,3) & 30.0 & 30.0 & 13/18 & 13/18 \\
Constant (500,1) & 70.0 & 40.0 & 3/18 & 2/18 \\
Constant (2000,2) & 60.0 & 30.0 & 16/18 & 1/18 \\
\bottomrule
\end{tabular}
\end{table}

Table~\ref{tab:scores} summarizes semantic agreement across 
methods. All seven LLMs outperform the keyword heuristic's 
40.0\% on synthetic stories. GPT 5.4 leads with 69.8\%, followed 
by Qwen 235B (65.2\%) and Claude Sonnet (64.8\%), while the 
remaining models achieve 58.9\%--63.7\%. Domain-block sign-flip 
comparisons confirm that every LLM outperforms the heuristic 
after Holm correction (all adjusted $p<.001$). These results 
establish improvement over lexical matching, rather than expert 
human configuration.

However, the apparent effectiveness depends on how agreement 
is defined. Under non-overlapping shot bands, LLM pass rates 
fall to 56.9\%--62.8\%, while the heuristic remains at 40.0\%. 
This sensitivity raises a central question: does a higher 
semantic score necessarily indicate a better execution decision? 
The operational analysis and input-independent controls below 
examine this distinction.

\subsection{Repository-Grounded Stories Change the Picture (RQ2)}

GPT 5.4 and Claude Sonnet each pass 15 of 18 reconstructed 
stories (83.3\%; exact 95\% interval 58.6--96.4\%). Other LLMs 
pass between 10 and 13, compared with only two for the heuristic. 
Under non-overlapping criteria, LLM pass counts decline to 
7--14. Wide confidence intervals and changing rankings limit 
conclusions about relative model performance.

The reconstructed stories also differ in requirement composition: 
15 of 18 references prioritize accuracy, compared with 162 of 
540 synthetic records. Higher aggregate pass rates therefore 
cannot be attributed solely to generalization across requirement 
sources. Moreover, some curated references incorporate NFR 
interpretations not explicitly stated in the translator-visible 
stories. These results provide descriptive evidence from 
repository-grounded scenarios rather than independently validated 
natural stakeholder requirements.

\subsection{When Plausible Settings Become Costly (RQ3)}

\begin{figure*}[t]
\centering
\includegraphics[width=.88\textwidth]{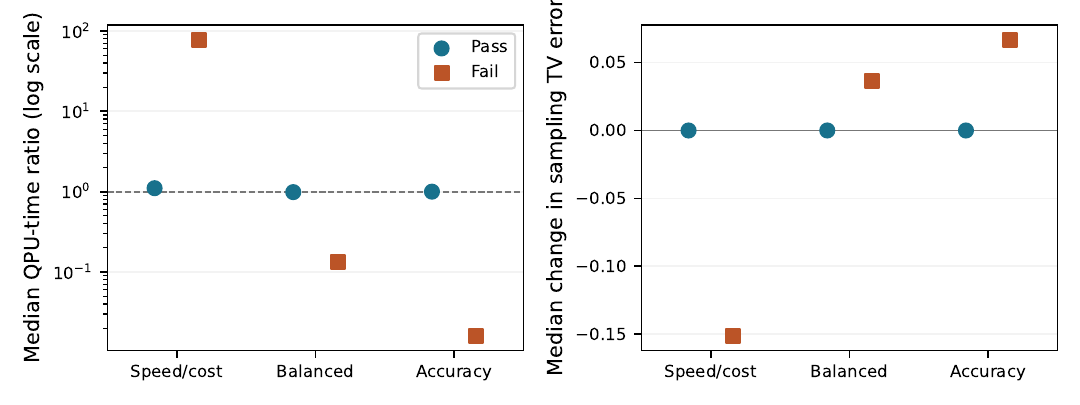}
\caption{Operational consequences of synthetic translations within 
intent categories, pooled across seven LLMs and the heuristic. 
Left: median predicted/reference QPU-time ratio, with the dashed 
line indicating parity. Right: median sampling-TV error change, 
where positive values indicate worse distribution estimation. 
Points summarize shared stories and circuit scenarios.}
\label{fig:operational}
\end{figure*}

\begin{table*}[t]
\caption{Operational outcomes within intent categories for valid 
LLM and heuristic predictions. $R_T$: median predicted/reference 
QPU-time ratio; $\Delta C$: median illustrative cost change 
(\$1.60 per modeled second); $\Delta E$: median sampling-TV 
error change.}
\label{tab:joint}
\centering\footnotesize
\begin{tabular}{lllrrrr}
\toprule
Tier & Intent & Semantic outcome & $n$ & $R_T$ & $\Delta C$ & $\Delta E$\\
\midrule
Syn. & Speed & Pass & 1236 & 1.10 & +0.001 & +0.000 \\
Syn. & Speed & Fail & 479 & 77.41 & +0.914 & -0.151 \\
Syn. & Balanced & Pass & 531 & 0.99 & -0.001 & +0.000 \\
Syn. & Balanced & Fail & 759 & 0.13 & -0.511 & +0.036 \\
Syn. & Accuracy & Pass & 849 & 1.00 & +0.000 & +0.000 \\
Syn. & Accuracy & Fail & 437 & 0.02 & -8.926 & +0.067 \\
Recon. & Speed & Fail & 16 & 8.07 & +6.611 & -0.044 \\
Recon. & Balanced & Fail & 8 & 7.30 & +52.198 & -0.107 \\
Recon. & Accuracy & Pass & 88 & 0.45 & -1.635 & +0.003 \\
Recon. & Accuracy & Fail & 32 & 0.10 & -7.866 & +0.015 \\
\bottomrule
\end{tabular}
\end{table*}

\textbf{Greater precision can violate resource priorities.}
Failed synthetic speed/cost translations consume a median of 
77.41 times the reference modeled QPU time, compared with 
1.10 for passing translations (Fig.~\ref{fig:operational}). 
Their median time increase is 0.571 seconds, equivalent to 
\$0.914 under the illustrative cost model. Although the large 
ratio partly reflects small reference budgets, including ten 
shots, it reveals how excessive sampling can undermine 
resource-prioritized requirements.

Interestingly, these failures improve sampling precision, with 
a median $\Delta E_{\mathrm{TV}}=-0.151$. The configurations 
therefore provide a computational benefit that conflicts with 
the declared priority. The problem is not execution failure 
but an inappropriate resource--precision trade-off.

\textbf{Lower cost can conceal inadequate sampling.}
Failed synthetic accuracy translations exhibit the opposite 
behavior: median $R_T=0.016$, compared with 1.00 for passes, 
while sampling-TV error increases by 0.067 rather than 0.000. 
These configurations appear cheaper because they sacrifice 
sampling precision. Balanced failures exhibit a similar pattern, 
with median $R_T=0.133$ and a TV-error increase of 0.036, 
although individual deviations vary in direction.

The reconstructed stories reinforce this distinction 
(Table~\ref{tab:joint}). Accuracy failures exhibit median 
$R_T=0.102$ and a TV-error increase of 0.015, compared with 
0.455 and 0.003 for passes. Even passing configurations can 
remain far from reference parity because category agreement 
permits substantial shot variation. All reconstructed speed 
and balanced predictions fail the primary rubric, producing 
excess modeled resource consumption without a passing subgroup 
for comparison.

\begin{table*}[t]
\caption{Operational consequences of failed synthetic translations 
by agent. Speed columns report failure count, median time ratio, 
and signed QPU-time increase. Accuracy columns report failure 
count and median sampling-TV error change. Invalid outputs 
remain semantic failures but are excluded from execution.}
\label{tab:modelcost}
\centering\footnotesize
\begin{tabular}{lrrrrr}
\toprule
Agent & Speed $n$ & Speed $R_T$ & Speed $\Delta T$ (s) & Accuracy $n$ & Accuracy $\Delta E$\\
\midrule
Qwen 80B & 28 & 84.1 & 0.555 & 55 & +0.067 \\
Qwen 235B & 76 & 85.7 & 1.345 & 26 & +0.127 \\
GPT OSS 120B & 42 & 86.8 & 0.577 & 54 & +0.067 \\
DeepSeek v4Pro & 36 & 85.5 & 0.596 & 54 & +0.067 \\
Gemma 4 31B & 115 & 10.2 & 0.540 & 41 & +0.052 \\
GPT 5.4 & 50 & 78.7 & 1.106 & 25 & +0.070 \\
Claude Sonnet 4.6 & 37 & 157.4 & 1.115 & 35 & +0.066 \\
Heuristic & 95 & 10.2 & 0.551 & 147 & +0.066 \\
\bottomrule
\end{tabular}
\end{table*}

\textbf{Failure frequency does not determine failure severity.}
Table~\ref{tab:modelcost} reveals another limitation of aggregate 
pass rates. GPT 5.4 produces 50 executable synthetic speed 
failures, with a median time ratio of 78.7 and increase of 
1.106 seconds. Gemma produces 115 failures, but with a lower 
median ratio of 10.2 and increase of 0.540 seconds. A model 
that fails less frequently can therefore exhibit larger 
conditional resource deviations when it fails. Because models 
fail on different story subsets, these comparisons are
descriptive.

\textbf{Compiler optimization cannot always compensate for 
oversampling.}
The counterfactual decomposition reveals that shots dominate 
many resource deviations. Across synthetic agent outputs, the 
median absolute shot contribution is 0.0888 seconds, compared 
with 0.000116 seconds for optimization. Nevertheless, the 
largest per-record absolute median optimization contribution 
reaches 11.37 seconds, demonstrating that compiler decisions 
can matter substantially for particular configurations.

Consider Qwen 235B's translation of \texttt{STORY\_392} from 
$(10,0)$ to $(4096,2)$. Increasing shots while preserving the 
reference compilation adds 29.114 modeled seconds. Changing 
optimization subsequently removes 9.846 seconds, leaving a 
net increase of 19.268 seconds, from 0.071 to 19.339 seconds. 
Compiler optimization partially offsets oversampling but 
cannot restore the intended resource trade-off in this 
illustrative case. Across comparable pooled groups, median 
absolute two-qubit gate deviation remains zero, providing no 
evidence of a universal increase in gate-based error exposure.

\subsection{Can a Configuration That Ignores Requirements 
Outperform AI?}

Perhaps the most revealing result comes from a configuration 
that never reads a requirement. The fixed $(500,1)$ control 
passes 70.0\% of synthetic stories, numerically exceeding 
GPT 5.4's 69.8\%. The cluster-bootstrap interval for their 
difference includes zero ($[-3.89,3.33]$ percentage points). 
Similarly, $(2000,2)$ passes 16 of 18 reconstructed stories, 
compared with 15 for the best LLMs. These results expose how 
overlapping scoring bands reward configurations without 
requiring interpretation of stakeholder intent.

\begin{table}[t]
\caption{Joint sensitivity analysis on valid synthetic outputs, 
irrespective of semantic outcome. $R_T$ and $\Delta E$ are 
medians. Constant configurations receive no requirement input.}
\label{tab:constantcost}
\centering\footnotesize
\begin{tabular}{llrr}
\toprule
Method & Intent & $R_T$ & $\Delta E$\\
\midrule
GPT 5.4 & Speed & 2.15 & -0.020 \\
GPT 5.4 & Balanced & 0.51 & +0.000 \\
GPT 5.4 & Accuracy & 0.50 & +0.002 \\
(500,1) & Speed & 4.81 & -0.041 \\
(500,1) & Balanced & 0.48 & +0.021 \\
(500,1) & Accuracy & 0.06 & +0.026 \\
(2000,2) & Speed & 18.70 & -0.063 \\
(2000,2) & Balanced & 1.95 & -0.005 \\
(2000,2) & Accuracy & 0.24 & +0.011 \\
\bottomrule
\end{tabular}
\end{table}

Operational evaluation tells a different story 
(Table~\ref{tab:constantcost}). Despite its 70.0\% semantic 
pass rate, $(500,1)$ consumes a median of 4.81 times the 
reference time on speed stories and increases sampling-TV 
error by 0.026 on accuracy stories. GPT 5.4 exhibits smaller 
deviations on both reported metrics: a speed time ratio of 
2.15 and an accuracy TV-error increase of 0.002. Meanwhile, 
$(2000,2)$ consumes 18.70 times the reference time on speed 
stories. Semantic agreement alone conceals these differences 
in resource and sampling behavior.

Removing overlapping bands reduces the synthetic pass rates 
of $(500,1)$ and $(2000,2)$ to 40.0\% and 30.0\%, respectively. 
Although this exposes scoring permissiveness, stricter bands 
do not necessarily establish correct engineering decisions. 
A stronger evaluation target would define requirement-specific 
feasible configurations through explicit resource budgets 
and measured task error.

Together, these findings reveal that neither semantic agreement 
nor resource efficiency alone establishes configuration quality. 
Trustworthy AI-assisted quantum configuration requires evaluating 
both against the intended computational trade-off.

\section{Discussions and Threats}\label{sec:discussion}
\subsection{Implications for Quantum Developers}

Successful circuit execution should not be the final criterion 
for accepting AI-generated configurations. Our findings motivate 
decision-support interfaces that expose the interpreted requirement, 
proposed settings, and expected resource--precision trade-offs. 
Such interfaces should flag excessive resource consumption for 
speed-focused workloads and distinguish genuine efficiency gains 
from undersampling in accuracy-focused workloads. When priorities 
conflict or remain ambiguous, clarification should precede 
configuration selection, extending approaches from infrastructure 
configuration~\cite{yang2026ambigiac} to quantum-specific outcomes.

NL2QConfig provides a foundation for evaluating repeated 
configuration decisions and tracing operational deviations to 
individual parameters. Its value lies in making these decisions 
inspectable rather than replacing developer judgment. Extending 
this approach to backend selection, error mitigation, layout, 
and scheduling requires requirement-specific evaluation criteria 
and operational metrics. Future developer studies should examine 
whether such support improves decision consistency, reduces 
effort, or prevents configuration defects.

\subsection{Reference and Construct Validity}

Semantic agreement, reference proximity, and stakeholder 
satisfaction represent distinct constructs. Curated configurations 
are not established optima, and repository sources rarely 
determine unique execution settings. Consequently, operational 
deviations quantify differences from study references rather 
than demonstrated stakeholder losses. Similarly, ideal-distribution 
TV error captures sampling precision, not noisy hardware fidelity 
or application-specific solution quality.

Reference uncertainty is particularly evident in the reconstructed 
dataset. Shot-derived categories identify 15 accuracy, two speed, 
and one balanced record, whereas human interpretation of 
story--NFR pairs identifies nine accuracy, five speed, and four 
balanced records. This discrepancy highlights the difficulty of 
reducing textual priorities to numerical configuration categories. 
Post-adjudication consensus ($\kappa=1.0$) does not independently 
validate these numerical references. Moreover, translators receive 
only user stories, leaving priorities expressed exclusively in 
separate NFR annotations unavailable. Reconstructed-tier results 
therefore measure agreement with curated references rather than 
definitive satisfaction of stakeholder intent.

\subsection{Internal and External Validity}

Because shots influence both semantic scoring and modeled QPU 
time, their observed associations are partly mechanical rather 
than independent evidence of semantic understanding. The 
counterfactual decomposition explains parameter contributions 
within the assumed model, with interaction effects assigned to 
optimization. Shared templates and cached circuit scenarios 
also limit independence, motivating domain-block statistical 
comparisons and descriptive operational summaries.

Generalizability is constrained by synthetic requirement templates, 
the small accuracy-heavy reconstructed dataset, and generic 
2--8-qubit circuit proxies. Cue-based circuit scaling, the assumed 
50-iteration workload, and additive timing constants simplify 
actual quantum execution. Physical calibration, hardware 
scheduling, classical computation, and queueing remain outside 
the model. Consequently, absolute resource and cost estimates 
are illustrative. Hardware experiments and application-specific 
quality measures are needed to establish operational suitability 
in real deployments.

\section{Conclusion}\label{sec:conclusion}

Successful quantum execution does not guarantee that a 
configuration satisfies its intended requirements. Through 
NL2QConfig, we demonstrate that although LLMs outperform 
keyword-based translation, semantic agreement alone can conceal 
substantial operational trade-offs. Failed speed-focused 
translations consume excessive modeled resources, while failed 
accuracy-focused translations reduce cost at the expense of 
sampling precision. Counterfactual decomposition explains the 
contributions of shots and compiler optimization, while 
input-independent controls expose the limitations of semantic 
scoring. Although bounded by curated references and proxy 
circuits, these findings motivate execution-grounded evaluation 
of AI-assisted quantum configuration. Future work should establish 
task-specific resource and accuracy bounds, expand independently 
annotated requirements, and evaluate developer-facing benefits. 
Ultimately, trustworthy quantum configuration requires aligning 
computational behavior with human intent, not merely generating 
plausible settings.

\bibliographystyle{IEEEtran}
\bibliography{references}

\begin{thebibliography}{10}
\providecommand{\url}[1]{#1}
\csname url@samestyle\endcsname
\providecommand{\newblock}{\relax}
\providecommand{\bibinfo}[2]{#2}
\providecommand{\BIBentrySTDinterwordspacing}{\spaceskip=0pt\relax}
\providecommand{\BIBentryALTinterwordstretchfactor}{4}
\providecommand{\BIBentryALTinterwordspacing}{\spaceskip=\fontdimen2\font plus
\BIBentryALTinterwordstretchfactor\fontdimen3\font minus
  \fontdimen4\font\relax}
\providecommand{\BIBforeignlanguage}[2]{{%
\expandafter\ifx\csname l@#1\endcsname\relax
\typeout{** WARNING: IEEEtran.bst: No hyphenation pattern has been}%
\typeout{** loaded for the language `#1'. Using the pattern for}%
\typeout{** the default language instead.}%
\else
\language=\csname l@#1\endcsname
\fi
#2}}
\providecommand{\BIBdecl}{\relax}
\BIBdecl

\bibitem{piattini2020talavera}
\BIBentryALTinterwordspacing
M.~Piattini, G.~Peterssen, R.~Perez-Castillo \emph{et~al.}, ``The {Talavera}
  manifesto for quantum software engineering and programming,'' in
  \emph{Proceedings of the 1st International Workshop on the QuANtum SoftWare
  Engineering \& pRogramming}, 2020. [Online]. Available:
  \url{https://ceur-ws.org/Vol-2561/paper0.pdf}
\BIBentrySTDinterwordspacing

\bibitem{sepulveda2024requirements}
S.~Sepulveda, A.~Cravero, G.~Fonseca, and L.~Antonelli, ``Systematic review on
  requirements engineering in quantum computing: Insights and future
  directions,'' \emph{Electronics}, vol.~13, no.~15, p. 2989, 2024.

\bibitem{qiskitoptimization}
\BIBentryALTinterwordspacing
{IBM Quantum}, ``Set transpiler optimization level,'' 2026, accessed October
  30, 2026. [Online]. Available:
  \url{https://quantum.cloud.ibm.com/docs/en/guides/set-optimization}
\BIBentrySTDinterwordspacing

\bibitem{destefano2023quantumfrontier}
M.~De~Stefano, F.~Pecorelli, D.~Di~Nucci, F.~Palomba, and A.~De~Lucia, ``The
  quantum frontier of software engineering: A systematic mapping study,''
  \emph{Information and Software Technology}, vol. 170, p. 107525, 2024, also
  available as arXiv:2305.19683.

\bibitem{sodhi2021quantum}
B.~Sodhi and R.~Kapur, ``Quantum computing platforms: Assessing the impact on
  quality attributes and {SDLC} activities,'' in \emph{2021 IEEE 18th
  International Conference on Software Architecture (ICSA)}.\hskip 1em plus
  0.5em minus 0.4em\relax IEEE, 2021, pp. 80--91.

\bibitem{lintq2024}
M.~Paltenghi and M.~Pradel, ``Analyzing quantum programs with {LintQ}: A static
  analysis framework for {Qiskit},'' \emph{Proceedings of the ACM on Software
  Engineering}, vol.~1, no. FSE, 2024.

\bibitem{hou2024llmse}
X.~Hou, Y.~Zhao, Y.~Liu, Z.~Yang, K.~Wang, L.~Li, X.~Luo, D.~Lo, J.~Grundy, and
  H.~Wang, ``Large language models for software engineering: A systematic
  literature review,'' \emph{ACM Transactions on Software Engineering and
  Methodology}, vol.~33, no.~8, 2024.

\bibitem{henderson2025programming}
E.~R. Henderson, J.~M. Henderson, J.~Ange, and M.~A. Thornton, ``Programming
  quantum computers with large language models,'' \emph{arXiv preprint
  arXiv:2506.18125}, 2025.

\bibitem{guo2025quanbench}
\BIBentryALTinterwordspacing
X.~Guo, M.~Wang, and J.~Zhao, ``{QuanBench}: Benchmarking quantum code
  generation with large language models,'' in \emph{Proc. IEEE/ACM ASE}, 2025,
  pp. 2657--2669. [Online]. Available:
  \url{https://doi.org/10.1109/ASE63991.2025.00218}
\BIBentrySTDinterwordspacing

\bibitem{pennylang2026}
A.~Basit, N.~Innan, M.~H. Asif, M.~Shao, M.~Kashif, A.~Marchisio, and
  M.~Shafique, ``A {PennyLane}-centric dataset to enhance {LLM}-based quantum
  code generation using {RAG},'' in \emph{2026 International Joint Conference
  on Neural Networks (IJCNN)}, 2026, pp. 1--8.

\bibitem{siavash2025llmqcode}
\BIBentryALTinterwordspacing
N.~Siavash and A.~Moin, ``Model-driven quantum code generation using large
  language models and retrieval-augmented generation,'' in \emph{Proc. ACM/IEEE
  MODELS}, 2025, pp. 260--266. [Online]. Available:
  \url{https://doi.org/10.1109/MODELS67397.2025.00031}
\BIBentrySTDinterwordspacing

\bibitem{zhang2026deployability}
T.~Zhang, S.~Pan, Z.~Zhang, Z.~Xing, and X.~Sun, ``Deployability-centric
  infrastructure-as-code generation: Fail, learn, refine, and succeed through
  llm-empowered devops simulation,'' in \emph{Proceedings of the ACM
  International Conference on the Foundations of Software Engineering (FSE)},
  2026.

\bibitem{yang2026ambigiac}
\BIBentryALTinterwordspacing
Z.~Yang, K.~Gruizenga, T.~Miao, P.~T.~J. Kon, H.~Guan, A.~Barto, and A.~Chen,
  ``Interactive clarification for cloud infrastructure-as-code synthesis,''
  arXiv:2604.02382 [cs.SE], 2026. [Online]. Available:
  \url{https://arxiv.org/abs/2604.02382}
\BIBentrySTDinterwordspacing

\bibitem{cohen1960}
J.~Cohen, ``A coefficient of agreement for nominal scales,'' \emph{Educational
  and Psychological Measurement}, vol.~20, no.~1, pp. 37--46, 1960.

\bibitem{stellarartifact}
\BIBentryALTinterwordspacing
{Durchmusterung contributors}, ``Quantum-enhanced support vector machines for
  stellar classification,'' 2023, verified October 30, 2026. [Online].
  Available: \url{https://github.com/edenian/durchmusterung}
\BIBentrySTDinterwordspacing

\bibitem{qdcartifact}
\BIBentryALTinterwordspacing
{IBM Quantum}, ``Quantum developer conference 2025: Challenge notebooks,''
  2025, verified October 30, 2026. [Online]. Available:
  \url{https://github.com/qiskit-community/qdc-challenges-2025}
\BIBentrySTDinterwordspacing

\bibitem{clopper1934confidence}
C.~J. Clopper and E.~S. Pearson, ``The use of confidence or fiducial limits
  illustrated in the case of the binomial,'' \emph{Biometrika}, vol.~26, no.~4,
  pp. 404--413, 1934.

\bibitem{mcnemar1947sampling}
Q.~McNemar, ``Note on the sampling error of the difference between correlated
  proportions or percentages,'' \emph{Psychometrika}, vol.~12, no.~2, pp.
  153--157, 1947.

\bibitem{holm1979simple}
S.~Holm, ``A simple sequentially rejective multiple test procedure,''
  \emph{Scandinavian Journal of Statistics}, vol.~6, no.~2, pp. 65--70, 1979.

\end{thebibliography}

\end{document}